\documentclass[aps,prl,reprint,twocolumn,preprintnumbers,nofootinbib,superscriptaddress]{revtex4-2}
\usepackage[T1]{fontenc}
\usepackage{amsmath,amssymb,bm}
\usepackage{float}
\usepackage[colorlinks=true,linkcolor=blue,citecolor=blue,urlcolor=blue]{hyperref}

\newcommand{\Q}{\mathbb{Q}}

\DeclareMathOperator{\im}{im}

\begin{document}
\title{Fortuitous operators in the six-dimensional \texorpdfstring{$A_1$ $(2,0)$}{A1 (2,0)} theory}
\author{Hee-Cheol Kim}
\affiliation{Department of Physics, POSTECH, Pohang 37673, Korea}
\affiliation{Asia Pacific Center for Theoretical Physics, POSTECH, Pohang 37673, Korea}
\author{Jehyun Lee}
\affiliation{Department of Physics, Korea Advanced Institute of Science and Technology, 291 Daehak-ro, Yuseong-gu, Daejeon 34141, Republic of Korea}
\author{Jaewon Song}
\affiliation{Department of Physics, Korea Advanced Institute of Science and Technology, 291 Daehak-ro, Yuseong-gu, Daejeon 34141, Republic of Korea}
\date{\today}

\begin{abstract}
We show that the six-dimensional $\mathcal{N}=(2, 0)$ theory of type $A_1$ contains a fortuitous operator at least at order $q^{27}$. 
We call a BPS operator fortuitous if its cohomology class cannot be generated by products of stress-tensor multiplet operators and their derivatives. By comparing the refined superconformal index with the index of stress-tensor composites subject to known relations, we identify a discrepancy at order $q^{27}$ in the flavor quintet sector transforming as a rotation singlet. Using the flavor Ward identity and tensor-branch restriction, we show that the upper and lower bounds on the graviton multiplicity coincide in this sector, thereby proving the existence of at least one fermionic fortuitous quintet operator. 
At the lower order $q^{45/2}$ we also construct a fermionic flavor doublet $W$ of stress-tensor composites whose tensor-branch restriction vanishes. If $W$ survives in the interacting cohomology, it is a BPS graviton invisible on the tensor branch. If it is $Q_{\rm BPS}$-exact, the index requires a fortuitous BPS operator already at $q^{45/2}$.
\end{abstract}
\maketitle
\setcounter{secnumdepth}{1}

\section{Introduction}

A fortuitous operator represents a nontrivial supercharge cohomology class whose existence depends on relations at finite $N$~\cite{Chang:2024zqi}. Such classes have been proposed to account for the microstates of supersymmetric black holes in holographic theories~\cite{Chang:2024zqi,Chang:2022mjp,Choi:2022caq,Choi:2023znd}. For recent developments, see~\cite{Chang:2023zqk,Budzik:2023vtr,Choi:2023vdm,Chen:2024oqv,Chang:2024lxt,deMelloKoch:2024pcs,Chang:2025rqy,Gadde:2025yoa,Chang:2025mqp,Chen:2025sum,Choi:2025bhi,Budzik:2025zvu,Gaikwad:2025ugk,Kim:2025vup,Belin:2025hsg,Choi:2025pqr,Chang:2025wgo,Behan:2025hbx,Behan:2026her,Choi:2026faq,Kim:2026mch,claude,Kibe:2026qid,deMelloKoch:2026sbd,deMelloKoch:2026cvn,Chen:2026brc,Li:2026eub,Kibe:2026gsg,Kim:2026vhg,Chang:2026oeo}. 
Direct enumeration of such operators is technically challenging. Alternatively, the superconformal index provides a much more amenable way to search for them. Once we obtain the full index, subtracting the contribution of multigravitons singles out charges at which to look for additional BPS operators. Establishing fortuity then requires determining which graviton composites are independent of $N$ in the interacting theory.


We apply this strategy to the six-dimensional $A_1$ $(2,0)$ theory. We define the graviton sector $\mathcal H_{\rm grav}$ as the subalgebra of the \emph{interacting $Q_{\rm BPS}$ cohomology} $\mathcal H_Q$ generated by the components of the stress-tensor multiplet $\mathcal D[2,0]$ and their derivatives~\cite{Cordova:2016emh,Beem:2015aoa}. We call a state \emph{fortuitous} if its class has a nonzero image in the quotient
\begin{equation}
 \mathcal H_{\rm fort}=\mathcal H_Q/\mathcal H_{\rm grav}.
\end{equation}
Our definition follows the notion of non-graviton cohomology in 4d $\mathcal N=4$ Yang-Mills theory~\cite{Choi:2022caq,Choi:2023znd,Choi:2023vdm}. The contribution of fortuitous states to the superconformal index is therefore given by $I_{A_1}-I_{\rm grav}$, where $I_{\rm grav}$ is the graviton index. This definition also agrees with that of Ref.~\cite{Chang:2024zqi} if all monotone operators are generated by the stress-tensor multiplet and its derivatives.
We review this strategy for 4d $\mathcal{N}=4$ SYM theory in Appendix~\ref{app:4d-gravitons}.

The interacting six-dimensional $A_1$ theory has no known Lagrangian description, so we cannot compute its $Q_{\rm BPS}$ cohomology directly from elementary fields as in four dimensions.
We therefore start with the free algebra $F$ generated by the BPS components of the stress-tensor multiplet and their derivatives. 
At rank one, the scalar moment maps obey a quadratic relation of the form $AC - B^2 = 0$. We impose this relation together with all its supersymmetry and translation descendants, which generate an ideal $J$ in $F$. The quotient $F/J$ then counts composites of stress-tensor components subject to these relations. Comparing its index $I_{F/J}$ with the full superconformal index $I_{A_1}$ singles out the charges for a candidate fortuitous operator.

To be more precise, we need to distinguish three types of ideals in $F$. First, let $J_{\rm UV}$ denote the ideal of all relations among stress-tensor composites in the interacting $Q_{\rm BPS}$ cohomology, so that $\mathcal H_{\rm grav}=F/J_{\rm UV}$. This should give us the true graviton cohomology. 
In addition, we consider restricting these composites to the tensor branch in analogy with the Cartan restriction in 4d $\mathcal{N}=4$ SYM. We denote the ideal generated by the composites that vanish under this restriction by $J_{\rm TB}$ and the index of the quotient $F/J_{\rm TB}$ by $I_{\rm TB}$. This is the one that would capture the `tensor branch' monotones. 

Now, we show that
\begin{equation}
 J\subseteq J_{\rm UV}\subseteq J_{\rm TB}.
 \label{eq:uv-ideals}
\end{equation}
The first inclusion follows from the quadratic moment-map relation, which reflects the absence of the $\mathcal D[0,4]$ multiplet in the OPE of two stress-tensor multiplets~\cite{Beem:2015aoa}.
There may, however, be additional relations in the interacting SCFT, so that $J$ and $J_{\rm UV}$ need not coincide.
We prove the second inclusion in Appendix~\ref{app:uv-ward} using the flavor Ward identity and residual supersymmetry. The key observation is that a relation in the interacting theory with a nonzero tensor-branch image would imply an additional relation among the scalar moment maps, contradicting the known structure of the protected scalar ring. 
So we have
\begin{align}
    F/J_{\rm TB} \subseteq F/J_{\rm UV} \subseteq F/J \ . 
\end{align}
Even though we do not know how to compute $\mathcal{H}_{\rm grav} = F/J_{\rm UV}$, we can explicitly compute $F/J$ and $F/J_{\rm TB}$ to bound the graviton multiplicity. 

Now, combining this with the full superconformal index, we can deduce the existence of the fortuitous state at a certain charge sector. 
We compute $I_{A_1}$ using the formula reviewed in Appendix~\ref{app:closed-index}~\cite{Okazaki:2026gwj,Bullimore:2026itn,Bullimore:2026mub}. We expand the index in $q$, which grades BPS operators by $E-\tfrac12(R_1+R_2)$, where $E$ is the scaling dimension and $R_1,R_2$ are the Cartan charges of ${\rm Spin}(5)_R$. 
We find that the first term in $I_{A_1}-I_{F/J}$ is $-q^{27}\chi_4(\mu)$, where $\chi_4(\mu)$ is the $SU(2)_F \subset {\rm Spin}(5)_R$ flavor quintet character. This term signals either a fermionic fortuitous operator or an additional relation among the bosonic composites counted by $F/J$. 
At order $q^{27}$, we find $F/J$ and $F/J_{\rm TB}$ coincide in the sector of flavor quintets that are rotation singlets. Thus $I_{F/J}$ gives the exact graviton contribution $I_{F/J_{\rm UV}}$ in the interacting theory at this charge sector. The discrepancy $-q^{27}\chi_4(\mu)$ therefore proves the existence of at least one fermionic fortuitous operator.

The first difference between $I_{F/J}$ and $I_{\rm TB}$ occurs at a lower order $q^{45/2}$. At this order we construct a fermionic flavor doublet $W$ which is nonzero in $F/J$ but vanishes on the tensor branch $F/J_{\rm TB}$. 
It remains open whether $W$ survives in the interacting cohomology $F/J_{\rm UV}$. If it does, it represents a BPS graviton invisible on the tensor branch, an analog of non-Coulomb gravitons~\cite{Choi:2025bhi,Kim:2026mch,Kibe:2026qid}. 
If it vanishes on $F/J_{\rm UV}$, this implies an additional bosonic operator outside the graviton sector. Therefore, we have a threshold fortuitous operator at this level. 
No non-Coulomb gravitons have been found in $\mathcal{N}=4$ $SU(2)$ SYM theory; if the situation is similar in 6d, the threshold fortuitous operator should exist at $q^{45/2}$.

\section{Stress-tensor composites and tensor-branch restriction}
\label{sec:stress-tensor-composites}
The six-dimensional $\mathcal N=(2,0)$ superconformal index counts, with signs, states on $S^5$ that saturate the BPS bound associated with a chosen supercharge $Q_{\rm BPS}$~ \cite{Bhattacharya:2008zy,Kim:2012ava,Kim:2012qf}. We write the index as
\begin{equation}
\hspace{-0.5em} I(q,\mu,\bm y)
=\operatorname{Tr}_{\delta=0}\!
\bigl[(-1)^F\! q^{E-\frac12(R_1+R_2)}
\mu^{R_2-R_1}\!\prod_{i=1}^{3}y_i^{j_i}\bigr],
\label{eq:index-definition}
\end{equation}
where $\delta=\{Q_{\rm BPS}, Q_{\rm BPS}^\dagger \} = E-2(R_1+R_2)-j_1-j_2-j_3$, with $j_i$ being the three Cartans of $\mathrm{Spin}(6)$ spacetime rotations and $R_i$ being the Cartans of the $\mathrm{Spin}(5)_R$ symmetry. In $\mathcal{N}=(1,0)$ language, $SU(2)_R \subset \mathrm{Spin}(5)_R$ is the R-symmetry and $SU(2)_F \subset \mathrm{Spin}(5)_R$ is the flavor symmetry. We use fugacities $q=e^{-\beta}$, $\mu=e^{-\beta m}$, and $y_i=e^{-\beta a_i}$ with $\sum_i a_i=0$. Here, $Q_{\rm BPS}$ is invariant under the rotation subgroup $SU(3)_{\rm rot}\subset \mathrm{Spin}(6)$. 

Upon computing the index for the $A_1$ theory, we get
\begin{align}
\begin{split}
 I_{A_1}(q,1,\bm 1)
 &=1+3q^3-6q^{7/2}+12q^4-18q^{9/2} \\
 &\quad+27q^5-36q^{11/2}+53q^6+O(q^{13/2}) \ , 
\end{split}
\end{align}
in the unrefined limit. 
The three states at $q^3$ form a flavor triplet capturing the $SU(2)_F$ flavor moment map. We write the full series up to $q^{27}$ in Appendix~\ref{app:closed-index}.

The index should contain the contribution from the stress-tensor multiplet $\mathcal D[2,0]$, which contains the lowest nontrivial half-BPS generator of the $A_1$ theory. Its role is visible from the plethystic logarithm of the refined index. Up to order $q^9$, we find
\begin{equation}
\operatorname{PL}\big[ I_{A_1} \big]
= I_{\mathcal D[2,0]}-I_{\mathcal D[0,4]}
  +O(q^{19/2}).
\label{eq:pl}
\end{equation}
Here $I_{\mathcal D[a,b]}$ denotes the index of the $\mathcal{D}[a, b]$ multiplet, which includes its conformal descendants \cite[App.~C]{Arai:2020uwd}. In particular, we have 
\begin{equation}
I_{\mathcal D[2,0]}=
\frac{q^3\chi_2-q^{7/2}\chi_1\sum_i y_i^{-1}
      +q^4\sum_i y_i}{\prod_{i=1}^3(1-qy_i)} ,
\label{eq:stress-index}
\end{equation}
where $y_1y_2y_3=1$ and $\chi_j=\chi_j(\mu)$ is the flavor $SU(2)_F$ character of dimension $j+1$. The denominator generates the three holomorphic derivatives. 

The subtraction of $\mathcal{D}[0, 4]$ in Eq.~\eqref{eq:pl} means that this multiplet that is generically allowed by symmetry is absent in the $A_1$ theory.
As we will see, this subtraction can be thought of as arising from relations among the `generators,' which in this case is the stress-tensor multiplet. 
To study the composites generated by the stress-tensor multiplet, we first form the free algebra $F$ of products of the letters in Eq.~\eqref{eq:stress-index} and their derivatives, with the usual fermionic signs. We then impose the relations among these products. Its generators are the even scalar triplet $A, B, C$, the odd generators $X_i, Y_i$, and the even generators $Z_i$, with $i=1,2,3$. We label each letter with the index degree $q^{r/2}$ by an integer $r$. The scalar, fermionic, and $Z_i$ letters have $r=6,7,8$, respectively, and each derivative adds two. 
We also introduce an additional grading $L$ (which is not a symmetry of the theory), which counts the number of letters in a composite, with a differentiated letter still counted once. For example, $A(\partial_i B)X_j$ has $L=3$ and $r=6+8+7=21$.

In the $\mathcal{N}=(1,0)$ language, the scalar letters $A, B, C$ are the holomorphic components of the $SU(2)_F$ moment map. A relation among their products accounts for the scalar singlet subtracted at $q^6$ in Eq.~\eqref{eq:pl}.

The free tensor multiplet on the tensor branch of the $A_1$ theory contains five real scalars $\phi^I$. Under $\mathrm{Spin}(4)\simeq SU(2)_R\times SU(2)_F\subset\mathrm{Spin}(5)_R$, the five scalars decompose as $\mathbf 5=(\mathbf 2,\mathbf 2)\oplus(\mathbf 1,\mathbf 1)$. We choose the highest-weight $SU(2)_R$ components of the hypermultiplet scalars to be
\begin{equation} \label{eq:hyperscalar}
x=\frac{\phi^1+i\phi^2}{\sqrt 2},\qquad
y=\frac{\phi^3+i\phi^4}{\sqrt 2}.
\end{equation}
The remaining scalar $\phi^5$ belongs to the $(1,0)$ tensor multiplet. The $SU(2)_F$ acts on the doublet $(x,y)$.

The $A_1$ Weyl reflection sends $(x,y)$ to $(-x,-y)$. The protected quarter-BPS ring is $\mathbb C[x,y]^{\mathbb Z_2}$ \cite[Eqs.~(2.3) and (2.14)--(2.15)]{Beem:2015aoa}, and the moment-map triplet gives its three quadratic generators,
\begin{equation}
\begin{pmatrix} A&B\\ B&C\end{pmatrix}
=\begin{pmatrix}x\\ y\end{pmatrix}
 \begin{pmatrix}x&y\end{pmatrix}.
\end{equation}
The symmetric square of the moment map decomposes into a quintet and a singlet, $\operatorname{Sym}^2\mathbf{3}=\mathbf{5}\oplus\mathbf{1}$. In the $A_1$ ring, the quintet consists of the five quartic monomials $x^4,x^3y,x^2y^2,xy^3,y^4$. The singlet is the determinant of the matrix above. So the ring has a single quadratic relation among the moment maps,
\begin{equation}
R=AC-B^2= x^2y^2-(xy)^2=0.
\label{eq:scalar-relation}
\end{equation}
This is the relation that explains $-I_{\mathcal D[0,4]}$ in Eq.~\eqref{eq:pl}, coming from the absence of $\mathcal D[0,4]$ in OPE of the stress-tensor multiplet in $A_1$ theory \cite{Beem:2015aoa}.
The numerical bootstrap gives further evidence for this absence. As the central charge $c$ approaches its numerical lower bound, the upper bound on the squared $\mathcal D[0,4]$ OPE coefficient tends to zero. With the stress-tensor two-point function normalized so that a single free tensor multiplet has $c=1$, the lower bound on $c$ extrapolates to the $A_1$ value $c=25$ as the cutoff is increased \cite{Beem:2015aoa}.

More generally, at a generic point on the tensor branch of $A_{N-1}$ theory, there are $N-1$ Abelian tensor multiplets, saisfying 
\begin{align}
(A,B,C)&=\sum_{s=1}^{N-1}(x_s^2,x_sy_s,y_s^2),\\
AC-B^2&=\sum_{s<t}(x_s y_t-x_t y_s)^2 ,
\end{align}
in an orthonormal Cartan basis. 
The sum on the RHS is empty for $A_1$ theory, but generically nonzero. So the $\mathcal D[0,4]$ singlet survives in the protected ring when $N\ge3$. 

The refined superconformal index of the $A_2$ theory agrees with the above statement. The plethystic logarithm of the $A_2$ index has no $-I_{\mathcal D[0,4]}$ subtraction. Up to $q^9$-order, we obtain
\begin{equation}\hspace{-0.5em}
\operatorname{PL}\! \big[ I_{A_2}  \big]\!
=\!I_{\mathcal D[2,0]}+I_{\mathcal D[3,0]}
  -I_{\mathcal D[1,4]}-I_{\mathcal D[2,4]}
  +O(q^{\frac{19}2}).
\end{equation}
We see two `generators' and two ` relations'. The two subtractions start at $q^{15/2}$ and $q^9$ order, respectively, come from the trace relations explained in Appendix~\ref{app:a2-traces}.

In the $A_1$ theory, we generate the descendants of $R$ with the derivatives $\partial_i$ and the six residual Poincar\'e supercharges $Q_i^{\dot a}$. These supercharges act on $Q_{\rm BPS}$ cohomology and transform in $(\overline{\mathbf 3},\mathbf 2)$ of $SU(3)_{\rm rot}\times SU(2)_F$, with $\dot a=1,2$. Enumerating the pairs $(i,\dot a)$ by $I=1,\ldots,6$, we obtain the ideal
\begin{equation}
J=\big\langle
  \partial^{\bm{\alpha}} Q_{I_1}\cdots Q_{I_k} R
  \ \big|\ 
  \bm{\alpha}\in\mathbb Z_{\geq 0}^3,\ \
  I_1<\cdots<I_k
\big\rangle_F ,
\label{eq:relation-ideal}
\end{equation}
where $k=0$ includes $R$ and its derivatives. Since each of these relations holds in the interacting cohomology, $J\subseteq J_{\rm UV}$. The quotient $F/J$ therefore bounds the graviton multiplicity from above. Additional relations can lower this multiplicity, as happens in four dimensions (Appendix~\ref{app:4d-gravitons}). We denote the the index of $F/J$ by $I_{F/J}$.




To compute the upper bound, we first generate the descendants of $R$. For example, $Q_i^{\dot1}$ acts on $(A,B,C)$ as $(0,X_i,2Y_i)$.
Then the superdescendent of the scalar relation gives
\begin{align}
\begin{split}
Q_i^{\dot{1}} R &= 2(AY_i-BX_i)=0,\\
\partial_i R &= (\partial_i A)C+A\partial_i C
                -2B\partial_i B=0.
\label{eq:relation-descendant-example}
\end{split}
\end{align}
Acting with two supercharges in opposite orders gives
\begin{equation}
Q_I Q_J R=-Q_J Q_I R+\{Q_I,Q_J\}R .
\end{equation}
The anticommutator either vanishes or gives a derivative, which is already included in Eq.~\eqref{eq:relation-ideal}. Each $Q_i^{\dot a}$ squares to zero. We can therefore write the descendants at a fixed degree, using each supercharge at most once in $F/J$. With six supercharges, we have $2^6=64$ expressions to check. The list of the relations includes $R$, $Q_I R$, $Q_I Q_J R$, $Q_I Q_J Q_K R$, and so on. Some of these expressions may vanish or be linearly dependent. We count the independent combinations of such relations. 

The ideal also identifies composites obtained by multiplying these relations by other letters. For example, multiplying $Q_i^{\dot{1}}R$ by $C$ with the relation \eqref{eq:relation-descendant-example} gives
\begin{equation}
[CAY_i]=[CBX_i]\qquad\text{in }F/J .
\end{equation}

At fixed length and charges, we construct a matrix whose columns correspond to monomials in $F$ and whose rows correspond to relations in $J$. The dimension of $F/J$ is then given by the number of columns minus the rank of this matrix. This procedure automatically accounts for relations among relations, or syzygies. For example, the first supersymmetry descendants $S_{i1}=AY_i-BX_i$ and $S_{i2}=BY_i-CX_i$ satisfy
\begin{equation}
 B S_{i1}-A S_{i2}-X_iR=0
\end{equation}
identically in $F$.

The rank calculation accounts for all relations in $J$, but additional relations may hold in the interacting cohomology. To test whether the upper bound is saturated, we now ask which of these composites remain independent on the rank-one tensor branch.

Let $\mathcal T$ be the algebra of polynomials in $x,y$, the free tensor fermions $\psi_i$ and their derivatives, subject to the Dirac equation $\sum_i\partial_i\psi_i=0$ and its derivatives. Each stress-tensor letter is bilinear in these fields and is invariant under the Weyl reflection that reverses their signs. This defines the restriction $\Phi:F\to\mathcal T^{\mathbb Z_2}$.
On the scalars in Eq.~\eqref{eq:hyperscalar} we normalize the supersymmetry action by
\begin{equation}
Q_i^{\dot{1}} x=0,\qquad Q_i^{\dot{1}} y=\psi_i ,
\end{equation}
so that the scalar and fermion are mapped to $A,B,C\mapsto x^2,xy,y^2$ and $X_i,Y_i\mapsto x\psi_i,y\psi_i$ under $\Phi$. To complete the map, we need the images of $Z_k$, the three bosonic letters contributing $q^4\sum_k y_k$ in the numerator of Eq.~\eqref{eq:stress-index}. We obtain them from the supersymmetry variations
\begin{align}
 Q_i^{\dot{1}}Y_j &= \epsilon_{ijk}(Z_k+\tfrac12\partial_kB),\\
 Q_i^{\dot{2}}X_j &= \epsilon_{ijk}(Z_k-\tfrac12\partial_kB).
\end{align}
The sum of these variations cancels the $\partial_k B$ terms and leaves $2\epsilon_{ijk}Z_k$. On the free tensor, $Q_i^{\dot{1}}\psi_j=\epsilon_{ijk}\partial_k x$ and $Q_i^{\dot{2}}\psi_j=-\epsilon_{ijk}\partial_k y$. With $Q_i^{\dot{1}}y=Q_i^{\dot{2}}x=\psi_i$, the Leibniz rule then gives
\begin{equation}
 \Phi(Z_k)=\tfrac12\epsilon_{kij}\psi_i\psi_j
            +\tfrac12(y\partial_kx-x\partial_ky).
\end{equation}
The first term comes from acting with the appropriate supercharge on the scalar in $x\psi_j$ or $y\psi_j$. The second comes from acting $Q$ on the fermion.

We can check that the relations are indeed preserved under $\Phi$ on the tensor branch. For example, the relations in Eq.~\eqref{eq:relation-descendant-example} hold on $\mathcal{T}$:
\begin{align}
\Phi(Q_i^{\dot{1}}R) &= 2(x^2y\psi_i-xy\,x\psi_i)=0,\nonumber\\
\Phi(\partial_iR) &= \partial_i\bigl(x^2y^2-(xy)^2\bigr)=0.
\end{align}
The supersymmetry transformation $Q_I$ and the map $\Phi$ commute: $\Phi(Q_I O)=Q_I\Phi(O)$. For the letter $B$, we have
\[
\Phi(Q_i^{\dot{1}}B)=\Phi(X_i)=x\psi_i
=Q_i^{\dot{1}}(xy)=Q_i^{\dot{1}}\Phi(B).
\]
For each of the twelve letters and each of the six residual supercharges, we use the supersymmetry transformations to evaluate both sides of $\Phi(Q_I O)=Q_I\Phi(O)$. The two expressions agree upon imposing $\sum_i\partial_i\psi_i=0$ and its derivatives in the free tensor multiplet. Since $\Phi(R)=0$, every supersymmetry or derivative descendant of $R$ has zero image, as do its products with other letters. Hence $\Phi$ takes equivalent composites to the same tensor polynomial and induces
\begin{equation}
\overline{\Phi}:F/J\longrightarrow\mathcal T^{\mathbb Z_2}.
\label{eq:restriction}
\end{equation}
The map preserves $r$, the flavor, and $SU(3)_{\rm rot}$ representations. A composite of $L$ letters in $F/J$ maps to a polynomial of degree $2L$ in $\mathcal{T}^{\mathbb{Z}_2}$
We define $I_{\rm TB}\equiv I_{\im\overline{\Phi}}$, which counts the span of these polynomials with fermion signs.

Since $J_{\rm TB}=\ker\Phi$, we have $F/J_{\rm TB}\simeq\im\overline{\Phi}$. The substitution above shows that $J\subseteq J_{\rm TB}$. The stronger inclusion $J_{\rm UV}\subseteq J_{\rm TB}$ follows from the Ward identity argument in Appendix~\ref{app:uv-ward}. The inclusions in Eq.~\eqref{eq:uv-ideals} imply
\begin{equation}
 F/J\twoheadrightarrow\mathcal H_{\rm grav}
 \twoheadrightarrow F/J_{\rm TB}.
\end{equation}
The graviton multiplicity at fixed charges is therefore bounded from above and below by the corresponding multiplicities in $F/J$ and $F/J_{\rm TB}$, respectively. These bounds apply separately to bosons and fermions after summing over lengths. When both bounds coincide for each parity, $I_{F/J}$ and $I_{\rm TB}$ give the exact coefficient of $I_{\rm grav}$ in that sector.

\section{A fortuitous state}
\label{sec:fortuitous-state}

We first compare the full superconformal index $I_{A_1}$ of the $A_1$ theory and the graded character $I_{F/J}$ of the quotient $F/J$ to find a candidate fortuitous state. 
We expand the index in powers of $q^{1/2}$ and decompose the coefficient at each order into irreducible characters of $SU(3)_{\rm rot}\times SU(2)_F$. 
%
We find that the two indices agree up to $q^{53/2}$, and first deviate at order $q^{27}$ in the rotation-singlet flavor-quintet $(\mathbf 1,\mathbf 5)$:
\begin{equation}
 I_{A_1}-I_{F/J}=-q^{27}\chi_4(\mu)+O(q^{55/2}) 
 \label{eq:quotient-full-index}
\end{equation}
Here $\chi_4(\mu)=\mu^4+\mu^2+1+\mu^{-2}+\mu^{-4}$. The minus sign means that the full index counts one fewer bosonic operator due to an additional relation in $J_{\rm UV}$ or one more fermionic operator in $(\mathbf 1,\mathbf 5)$ representation than the operators counted by the $F/J$ index.  
To rule out the former possibility, we apply the two bounds of Sec.~\ref{sec:stress-tensor-composites} to this representation at $r=54$.

We count the quintets in $F/J$ and the independent images of these composites on the tensor branch. At each length $L$ we find
\[
\begin{array}{c|rrrr|r}
 L & 3 & 4 & 5 & 6 & \text{Total}\\ \hline
 F/J   & 8 & 947 & 4608 & 425 & 5988\\
 F/J_{\rm TB} & 8 & 947 & 4608 & 425 & 5988
\end{array}
\]
All these quintets are bosonic since only fermionic letters have odd $r$ and the total degree is even. Since composites of different lengths map to polynomials of different degrees, their images remain independent when we combine the four $L$'s. The upper and lower bounds on the graviton multiplicity therefore coincide. By Eq.~\eqref{eq:uv-ideals}, the interacting graviton sector contains exactly $5988$ bosonic quintets and no fermionic quintets in this sector.


The full index gives a multiplicity of $5987$ in the same sector. Subtracting the graviton contribution now gives the signed multiplicity in $\mathcal H_{\rm fort}$,
\[
 n_B^{\rm fort}-n_F^{\rm fort}=5987-5988=-1 .
\]
Thus $n_F^{\rm fort}=n_B^{\rm fort}+1\geq1$. This proves that the interacting $A_1$ theory contains at least one fermionic fortuitous BPS state at order $q^{27}$ in ({\bf 1},{\bf 5}) representation.



Resolving this quintet requires the refined index. In the Schur specialization, its contribution to $I_{A_1}-I_{F/J}$ cancels against other contributions, and the two indices agree to all orders (Appendix~\ref{app:schur-quotient}).

It is also interesting to ask whether all graviton composites counted by $F/J$ remain independent on the tensor branch. We actually find that $I_{F/J}$ and $I_{\rm TB}$ first differ at order $q^{45/2}$, where $I_{F/J}$ still agrees with the full index. At this order we explicitly construct a fermionic stress-tensor doublet $W$ that is nonzero in $F/J$ and vanishes identically when expressed in free tensor fields. To isolate $W$, we restrict the $44$ rotation-singlet flavor doublets in the $L=5$ sector to the tensor branch. Their images contain only $43$ independent doublets. This fixes, up to normalization, the linear combination whose restriction vanishes, and we give its explicit expression in stress-tensor letters in Eq.~\eqref{eq:w-compact}. Its supersymmetry and translation descendants also vanish because these operations commute with restriction. Counting the independent descendants shows that $W$ and its descendants account for $I_{A_1}-I_{\rm TB}$ up to $q^{25}$ (Appendices~\ref{app:rank-certificate}). 

The interpretation of the $q^{45/2}$ term and its descendants depends on whether $W$ survives in the interacting $Q_{\rm BPS}$ cohomology. If $W$ survives in the interacting cohomology, it accounts for this term as a BPS graviton invisible on the tensor branch which would become a `non-tensor graviton', analogous to a non-Coulomb graviton in 4d \cite{Kim:2026mch, claude, Kibe:2026qid}. 
On the other hand, if $W$ is $Q$-exact, removing it increases the graviton index by $\chi_1(\mu)q^{45/2}$. A four-dimensional analogue occurs in $\mathcal N=4$ $SU(2)$ Yang--Mills theory at order $t^{24}$ \cite{Choi:2023znd}. There, a composite that survives in $F/J$ and vanishes under Cartan restriction turns out to be $Q$-exact (meaning that $F/J$ overcounts), while a distinct operator $O_{24}$ represents a nontrivial fermionic class (see Appendix~\ref{app:4d-gravitons} for the Cartan graviton count and $O_{24}$). In six dimensions, $I_{A_1}$ agrees with $I_{F/J}$ at order $q^{45/2}$. If removing $W$ is the only correction to the graviton count in the doublet sector, a compensating contribution of $-\chi_1(\mu)q^{45/2}$ is required. If a non-tensor graviton is forbidden in $A_1$ theory, the index points to a fermionic doublet distinct from $W$ as a candidate fortuitous BPS state already at $q^{45/2}$. 


\section{Discussion}

We have proven non-perturbatively that the 6d $\mathcal{N}=(2,0)$ $A_1$ theory contains at least one fermionic fortuitous BPS state at order $q^{27}$ transforming as a flavor quintet and a rotation singlet. The key step is to use the flavor Ward identity and the tensor-branch restriction to rule out additional relations among graviton composites in this sector (Appendix~\ref{app:uv-ward}). With this idea, we can concretely establish the existence of this state from the refined index without constructing the operator explicitly.  

It remains to construct a local operator representing this quintet. One possible approach is to use the circle compactification of the $A_1$ theory to 5d maximally supersymmetric $SU(2)$ Yang-Mills theory. Its instanton sectors account for momentum around the compactification circle  (Appendix~\ref{app:closed-index}). One would need to identify a $Q_{\rm BPS}$ cohomology class with the required charges and show how it lifts to a local operator in six dimensions.

The technique we developed for counting graviton cohomology is considerably more efficient than conventional brute-force methods based on counting elementary letters and imposing gauge invariance. We reconstruct the multi-graviton spectrum starting from the vanishing of a particular OPE coefficient in the stress-tensor multiplet OPE. A similar idea has been employed in recent work on enumerating monotone states, namely Schur operators, in 4d $\mathcal{N}=2$ SCFTs~\cite{Agarwal:2018zqi,Kang:2025zub,Kang:2026nge,Kang:2026ona,Kang:2026ney,Annamalai:2026sdh}. More broadly, our approach opens the way to a systematic search for fortuitous operators in SCFTs across dimensions. Its manifest gauge invariance and nonperturbative nature should enable efficient counting of graviton cohomology even in strongly coupled SCFTs with no known Lagrangian description.

It would also be interesting to understand whether our definition of fortuitous states is equivalent to that of Ref.~\cite{Chang:2024zqi}. This amounts to determining whether the graviton sector $F/J_{\rm UV}$ exhausts the monotone cohomology of the $A_1$ theory. An explicit construction of the fermionic quintet would allow us to test whether it can be lifted to a nontrivial $Q_{\rm BPS}$-cohomology class in higher-rank theories.
More generally, it would be interesting to extend our analysis to large $N$ and large charges to see whether the growth of fortuitous states can account for the entropy of supersymmetric black holes~\cite{Chang:2024zqi,Chang:2022mjp,Choi:2022caq,Choi:2023znd}.

\vspace{0.3cm}
\begin{acknowledgments}
HK is supported by the National Research Foundation of Korea (NRF) grant funded by the Korean government (MSIT) (2023R1A2C1006542). The research of JL and JS is supported by the National Research Foundation of Korea (NRF) Grants RS-2024-00405629, RS-2026-25482546. The research of JS is also supported by the KAIST-KIAS collaboration program. 
\end{acknowledgments}

\paragraph{AI statement.}
The authors used ChatGPT Astra (OpenAI) and Claude Fable (Anthropic) to assist with calculations and proofreading. The authors take responsibility for the results and their interpretation.

\bibliographystyle{apsrev4-2}
\bibliography{references}

\appendix
\raggedbottom

\section{Tensor-branch restriction of graviton composites}
\label{app:uv-ward}
In this appendix we show that any relation among stress-tensor composites in the interacting $Q_{\rm BPS}$ cohomology also holds on the tensor branch, namely $J_{\rm UV}\subseteq J_{\rm TB}$. We basically adapt the four-dimensional argument of Ref.~\cite[Sec.~3.4.2]{Kibe:2026gsg} to six dimensions.

The strategy is as follows: Suppose, to the contrary, that a $Q$-exact composite has a nonzero tensor-branch restriction. Using the flavor current and supersymmetry, we successively remove derivatives and reduce the composite to a polynomial in the scalar moment maps, preserving $Q$-exactness and keeping its tensor-branch restriction nonzero at each step. However, the protected scalar ring of the $A_1$ theory is generated by $A,B,C$ subject only to the relation $AC=B^2$~\cite{Beem:2015aoa}. Any polynomial in $A,B,C$ with a nonzero tensor-branch restriction therefore represents a nontrivial class in $Q$-cohomology, contradicting $Q$-exactness. 

\paragraph{Removing derivatives}
Consider the moment map $A$ with charge $+2$ under the Cartan of $SU(2)_F$. The ordinary flavor charge $\mathcal F$ commutes with translations, so $\mathcal F(\partial_i A)=2\partial_i A$. To remove a derivative, we weight the flavor current integral by a holomorphic polynomial $f(\xi)$. For a flavor generator $\mathcal F$ with moment map $M$, we define the mode
\begin{equation}
 D_f=c\oint_{S^5} f(\xi)\,d\xi^1\wedge d\xi^2\wedge d\xi^3\wedge M^{(2)}(\xi),
 \label{eq:flavor-mode}
\end{equation}
where $M^{(2)}$ is the second supersymmetry descendant of $M$ and the sphere encloses the insertion at $z$. For the Cartan generator, we will show that in $Q$-cohomology
\[
 D_f A(z)=2f(z)A(z).
\]
To see how this action removes a derivative, let us take $f(\xi)=\xi^j$. Differentiating with respect to $z^i$ and setting $z=0$, we find
\[
 D_{\xi^j}\bigl(\partial_i A(0)\bigr)
 =\left.2\bigl(\delta_i^j A(z)+z^j\partial_i A(z)\bigr)\right|_{z=0}=2\delta_i^j A(0).
\]

\paragraph{The flavor Ward identity}
We use supersymmetric descent as in the four-dimensional construction of Ref.~\cite{Budzik:2022mpd,Budzik:2023xbr} and~\cite[Sec.~2.1]{Bomans:2023mkd}. The descendants of $M$ are
\begin{equation}
 M^{(k)}(\xi)=\frac{1}{k!}d\bar\xi^{i_1}\wedge\cdots\wedge d\bar\xi^{i_k}
 G_{i_1}\cdots G_{i_k}M(\xi),
\end{equation}
where $G_i$ are three other Poincar\'e supercharges satisfying $\{Q,G_i\}=\bar\partial_i$.
Using $QM=0$, we find
\[
 QM^{(2)}=\bar\partial M^{(1)},\qquad
 \bar\partial M^{(2)}=QM^{(3)}.
\]
Since $f$ is holomorphic, the first identity makes the $Q$-variation of the integrand in Eq.~\eqref{eq:flavor-mode} a total derivative on the sphere. Thus $[Q,D_f]=0$, so $D_f(Q\Lambda)=Q(D_f\Lambda)$.

Consider two $Q$-closed operators $a(z)$ and $b(0)$ with $z\ne0$. Let $\mathcal J_f$ denote the integrand in Eq.~\eqref{eq:flavor-mode}, including $c$. By the second descent relation and Stokes' theorem, we can deform a sphere enclosing both insertions into two small spheres, one around each insertion. This gives the flavor Ward identity in $Q$-cohomology,
\begin{equation}
 \oint_{S^5_{z,0}}\mathcal J_f
 =\oint_{S^5_z}\mathcal J_f+\oint_{S^5_0}\mathcal J_f ,
\end{equation}
where the integrals act on $a(z)b(0)$.

To obtain the action on the product $ab$, we take $z\to0$. Since antiholomorphic translations are $Q$-exact, the OPE is holomorphic in $Q$-cohomology. In three complex dimensions its coefficients extend across $z=0$. The constant term defines $ab$, and convergence of the radial OPE allows us to extract it inside the fixed outer sphere.

On $S^5_z$ the weight in local coordinates $w=\xi-z$ is $f(w+z)=f(w)+O(z)$. Since the OPE is regular, only $f(w)$ contributes in the limit. The two small spheres therefore give $(D_fa)b$ and $a(D_fb)$, respectively. We thus obtain the Leibniz rule, as in the four-dimensional argument of Ref.~\cite[Eq.~(3.34)]{Kibe:2026gsg},
\begin{equation}
 D_f(ab)=(D_fa)b+a(D_fb).
 \label{eq:flavor-ward}
\end{equation}
Since we apply the Ward identity at separated points before taking the limit, contact terms supported only at $z=0$ do not contribute.

\paragraph{Action on individual letters}
For $f=1$, the flavor current multiplet identifies the integral in Eq.~\eqref{eq:flavor-mode} with the ordinary flavor charge up to normalization~\cite[Eqs.~(2.23)--(2.24)]{Kuzenko:2015xiz}.\footnote{Write the $(1,0)$ supercharges as $q_a^\pm$ with $SU(2)_R$ weights $\pm\tfrac12$ and $a=0,1,2,3$. We take $q_0^+=Q$, $q_i^-=G_i$ and $\{q_a^+,q_b^-\}=P_{ab}=-P_{ba}$, with $P_{0i}=\bar\partial_i$. The moment map satisfies $q_a^+M=0$ and $q_a^+M^0=q_a^-M$, where $M^0=-R_-M$. The current is proportional to $j_{ab}=q_a^-q_b^-M+\tfrac12 P_{ab}M^0$. Adding $\tfrac12 P_{0i}M^0$ to $j_{0i}$ and subtracting $\tfrac12 P_{ij}M^0$ from $j_{ij}$ changes the current by a total divergence that leaves the charge unchanged. The improved components are $j'_{0i}=Q(G_iM^0)$ and $j'_{ij}=G_iG_jM$. Only the latter contribute in cohomology, and their flux gives $D_1$ up to normalization.} We choose $c$ so that $D_1=\mathcal F$.

Averaging the four supersymmetry bounds at fixed $R=(R_1+R_2)/2$ gives $h=E-4R\geq0$. Since the current has dimension five and zero R-charge, a mode of degree $n$ in $\xi-z$ lowers $h$ by $n$ about the insertion at $z$. The letters $A,B,X_j$ have $h=0,0,\tfrac12$, respectively. Hence all positive powers of $\xi-z$ in the Taylor expansion of $f(\xi)$ annihilate these letters, leaving
\[
 D_f a(z)=f(z)\mathcal F a(z),\qquad a=A,B,X_j .
\]
For their derivatives we differentiate the entire right-hand side, including $f(z)$, as in the example of $\partial_i A$ above.

\paragraph{Reduction to the scalar moment maps}
Let $P$ be the $Q$-exact composite with $\Phi(P)\ne0$ assumed above. Since $[h,Q]$ is proportional to $Q$ and $\Phi$ preserves $h$, we may choose a component of definite $h$ with nonzero restriction. With residual supersymmetry $Q_i^{\dot1}$, we have
\begin{align*}
 Q_i^{\dot1} A&=0,\quad Q_i^{\dot1} B=X_i,\quad Q_i^{\dot1} C=2Y_i,\\
 Q_i^{\dot1} X_j&=\tfrac12\epsilon_{ijk}\partial_k A,\quad
 Q_i^{\dot1} Y_j=\epsilon_{ijk}(Z_k+\tfrac12\partial_k B).
\end{align*}
Acting on $AC=B^2$ with $Q_j^{\dot1}$ and $Q_i^{\dot1} Q_j^{\dot1}$, respectively, we obtain
\begin{align*}
 AY_j&=BX_j,\\
 A\epsilon_{ijk}(Z_k+\tfrac12\partial_k B)
 &=X_iX_j+\tfrac12 B\epsilon_{ijk}\partial_k A .
\end{align*}
Multiplying $P$ by a sufficiently high power of $A$, we can use these relations and their derivatives to express $A^mP$ in terms of $A,B,X_i$ and their derivatives. For example, $A^2CY_i=(AC)(AY_i)=B^3X_i$. Since $A$ is $Q$-closed, $A^mP$ is still $Q$-exact, while its tensor-branch restriction $x^{2m}\Phi(P)$ remains nonzero.

We use the free tensor expression to choose a mode whose action on the interacting composite leaves a nonzero restriction. By Eq.~\eqref{eq:flavor-ward}, it suffices to check its action on $A,B,X_j$ and their derivatives. Denote the Cartan and raising modes by $D_f$ and $N_f$, with $N_1B=A$. To remove a fermion we use $U_{i,f}=[D_f,Q_i^{\dot1}]$, which preserves $Q$-exactness since $\{Q,Q_i^{\dot1}\}=0$. From $D_fX_j=fX_j$ and $D_f A=2fA$ we obtain
\[
 U_{i,f}X_j=\epsilon_{ijk}\bigl((\partial_k f)A+\tfrac12 f\partial_k A\bigr).
\]
For $f(\xi)=\xi^k$ this gives $U_{i,f}X_j(0)=\epsilon_{ijk}A(0)$. For general $f$, substituting $A=x^2$ gives $\epsilon_{ijk}x\partial_k(fx)$. The action on the three bilinears $x^2,xy,x\psi_j$ follows from
\begin{align*}
 D_f(x,y,\psi_j)&=(fx,-fy,0),\\
 N_f(x,y,\psi_j)&=(0,fx,0),\\
 U_{i,f}(x,y,\psi_j)&=(0,f\psi_i,\epsilon_{ijk}\partial_k(fx)).
\end{align*}
We keep total derivatives throughout. At each step let $P_{\rm TB}$ denote the restriction of the composite, initially $x^{2m}\Phi(P)$. We choose a mode acting only on letters of maximal $h$ in $P_{\rm TB}$. With $n$ derivatives a scalar has $h=n$ and a fermion has $h=n+\tfrac12$.

Suppose first that such a letter is $\partial^\alpha x$ or $\partial^\alpha y$ with $|\alpha|=n>0$. Taking $f(\xi)=\xi^\alpha/\alpha!$, we have at the origin
\[
 N_f(\partial^\alpha y)=x,\qquad
 D_f(\partial^\alpha x)=x .
\]
We use $N_f$ if $\partial^\alpha y$ appears in $P_{\rm TB}$ and $D_f$ otherwise. Since $\partial^\beta f(0)=\delta_{\alpha\beta}$ and no scalar has more than $n$ derivatives, only the chosen letter contributes. By the Leibniz rule, its action amounts to differentiating $P_{\rm TB}$ with respect to that letter and multiplying by $x$, so the result is nonzero.

For a fermion with $n$ derivatives, we instead use $U=\sum_i U_{i,f_i}$ with each $f_i$ homogeneous of degree $n+1$. Only the variation of a fermion with $n$ derivatives supplies the $n+1$ derivatives needed for a nonzero result at the origin. We find
\[
 U(\partial^\alpha\psi_j)=x\,\partial^\alpha v_j,\qquad
 v=\nabla\times f,\qquad |\alpha|=n .
\]
These shifts respect the free Dirac equation $\partial_j\psi_j=0$ and its derivatives precisely when $\nabla\cdot v=0$. Conversely, every divergence-free homogeneous vector polynomial $v$ of degree $n$ arises this way.\footnote{Take $f(\xi)=-\xi\times v(\xi)/(n+2)$. Homogeneity and $\nabla\cdot v=0$ imply $\nabla\times(\xi\times v)=-(n+2)v$, so $\nabla\times f=v$.} We can therefore choose $U$ to replace one independent fermion component $\theta$ in $P_{\rm TB}$ by $x$ while annihilating the others. Writing $P_{\rm TB}=P_0+\theta P_1$, where neither coefficient contains $\theta$ and $P_1\ne0$, we find $UP_{\rm TB}=xP_1\ne0$.

Each step lowers $h$ while preserving $Q$-exactness and keeping the tensor-branch restriction nonzero. At $h=0$ we would obtain a $Q$-exact polynomial in $A$ and $B$ that is nonzero at $A=x^2$ and $B=xy$. This contradicts the known protected scalar spectrum of the $A_1$ theory. This completes the proof of the inclusion
\begin{equation}
 J_{\rm UV}\subseteq J_{\rm TB}.
\end{equation}

\section{Closed expression for the six-dimensional index}
\label{app:closed-index}

We compute the superconformal index of the $A_{N-1}$ theory using the closed expression proposed in Refs.~\cite{Okazaki:2026gwj,Bullimore:2026itn,Bullimore:2026mub}.\footnote{For earlier studies of the $(2,0)$ index using giant
graviton expansions, see
Refs.~\cite{Arai:2020uwd,Imamura:2022aua,Hayashi:2024aaf,Chen:2026fpe}.} In these works, the authors reduce the 6d (2,0) theory along a circle that shrinks on an $S^3\subset S^5$. The resulting five-dimensional theory has a principal Nahm pole boundary condition that fixes the Coulomb parameters.

Here we explain how the same specialization follows from a contour integral representation of the index based on the proposed $SL(4,\mathbb Z)$ modular relation. In this approach, the integral over the tensor scalars fixes the Coulomb fugacities. The derivation will be presented in detail in Ref.~\cite{KimRazamat:toappear}.

Localization of five-dimensional maximally supersymmetric Yang-Mills theory on the squashed $S^5$ gives an integral over the real Coulomb parameters $\lambda_a$. The integrand contains a classical factor and three fixed-point contributions, each given by a partition function on $S^1\times\mathbb R^4$~\cite[Sec.~2]{Kim:2012qf}. The three angular periods $\omega_i=1+a_i$ and the index-circle period $\omega_4=-2\pi i/\beta$ correspond to the four cycles of the generic $\mathbb T^4$ fiber. Orientation-preserving changes of basis of these cycles motivate an $SL(4,\mathbb Z)$ action on the partition function~\cite[Sec.~7.3]{Gadde:2020bov}. This modular transformation is closely related to the modular relation conjectured in~\cite{Lockhart:2012vp} in the topological string description.

For a free tensor multiplet, this modular relation has been explicitly verified~\cite{Narukawa:2003ltf,Kim:2012qf}. Ref.~\cite{KimRazamat:toappear} proposes that the same relation holds at the level of the integrand for the non-Abelian theory. In this proposal the product of the three fixed-point blocks is replaced by a single dual block $Z_D=Z_{{\rm pert},D}Z_{{\rm inst},D}$ obtained by evaluating the third fixed-point block at the modularly transformed parameters.
The corresponding $SL(4,\mathbb Z)$ transformation exchanges $(\omega_3,\omega_4)\mapsto(\omega_4,-\omega_3)$.
Keeping $m$ and $\lambda_a$ fixed, we thus obtain
\begin{align}
 X_3&=\frac{1}{\omega_3}
   \bigl(\omega_1,\omega_2,-\omega_4,m+\tfrac32,i\lambda_a\bigr),
   \nonumber\\
 X_D&=\frac{1}{\omega_4}
   \bigl(\omega_1,\omega_2,\omega_3,m+\tfrac32,i\lambda_a\bigr).
 \label{eq:app-index-parameter-map}
\end{align}
Exponentiating the entries of $X_D$ with $2\pi i$ gives
\[
 (u,v,Q,M)=(qy_1,qy_2,qy_3,q^{3/2}\mu),\qquad
 z_a=e^{-i\beta\lambda_a}.
\]
In particular, the instanton fugacity changes from $e^{-2\pi i\omega_4/\omega_3}$ to $Q=e^{2\pi i\omega_3/\omega_4}$. This choice singles out $y_3$ in the instanton expansion, while the index is symmetric in the three $y_i$.

For the M-string elliptic genus, integrating over the tensor scalars in the integral expression of the 6d index gives each string stretched between adjacent M5-branes a winding weight $M=\sqrt{uvQ}\,\mu$~\cite{KimRazamat:toappear}. In the 5d description this amounts to evaluating the gauge fugacities in the dual frame at
\[
 z_{a,a+1}=M,\qquad z_{ab}\equiv z_a/z_b=M^{b-a}.
\]

At this specialization the perturbative contribution is
\[
 R_N=\prod_{h=1}^{N-1}\frac{D(uvM^h)}{D(M^{h+1})},
 \qquad D(x)=\prod_{j,k\geq0}(1-xu^jv^k).
\]
At the same point the instanton contribution vanishes unless the Young diagrams are nested. Dividing out the free $U(1)$ contribution, we obtain
\begin{align}
 I_{A_{N-1}}
 &=\frac{R_N}{Z_{{\rm inst},D}^{U(1)}}
   \sum_{Y_1\subseteq\cdots\subseteq Y_N} Q^{|\bm Y|}
       \mathcal W(\bm Y),\nonumber\\
 \mathcal W(\bm Y)&=\prod_{a,b=1}^N\prod_{s\in Y_a} W(T_{ab}(s)),
       \label{eq:app-closed-index}\\
 W(T)&=\frac{(1-TM/(uv))(1-T/M)}{(1-T)(1-T/(uv))},\nonumber\\
 T_{ab}(s)&=M^{b-a}u^{-h_a(s)}v^{\ell_b(s)+1}.
 \nonumber
\end{align}
Here $|\bm Y|=\sum_a |Y_a|$, and for a box $s=(i,j)$ we use $h_a(s)=Y_{a,i}-j$ and $\ell_b(s)=Y^T_{b,j}-i$. The instanton factor of the free tensor is
\[
 Z_{{\rm inst},D}^{U(1)}
 =\mathrm{PE}\!\left[
 \frac{Q}{1-Q}\frac{M+uv/M-u-v}{(1-u)(1-v)}\right].
\]
For the $A_1$ theory studied in the main text, $z_{12}=M$ gives $R_2=D(uvM)/D(M^2)$ and the sum runs over pairs $Y_1\subseteq Y_2$.

For $A_1$ and $A_2$, the expansion of Eq.~\eqref{eq:app-closed-index} agrees through $q^7$ with the wrapped M2-brane calculation of Ref.~\cite[Eqs.~(105)--(106)]{Arai:2020uwd} upon identifying $(\check q,\check u,\check y_i)=(q^{3/4},\mu^{-1},y_i)$.

In the Schur limit $M=uv$, both $R_N$ and the box weights of the nested diagrams become one. The sum then counts nested diagrams by their total number of boxes and gives the $U(N)$ result of Ref.~\cite{Kim:2012ava}, normalized to unit vacuum weight. Dividing by the free tensor removes the $s=1$ factor, leaving the vacuum character of the $\mathcal W_N$ algebra~\cite[Eq.~(3.6)]{Bullimore:2014upa},
\[
 \left.I_{A_{N-1}}\right|_{M=uv}
 =\prod_{s=2}^{N}\prod_{n=s}^{\infty}(1-Q^n)^{-1}.
\]

We first expand the index at generic fugacities and then set $y_1=y_2=y_3=1$, keeping the flavor fugacity $\mu$ arbitrary. This gives $u=v=Q=q$ and $M=q^{3/2}\mu$.
Since the leading discrepancy in Eq.~\eqref{eq:quotient-full-index} is a rotation singlet, it is unaffected by this specialization,
\begin{align}
 \left.(I_{A_1}-I_{F/J})\right|_{y_i=1}
 &=-q^{27}(\mu^4+\mu^2+1+\mu^{-2}+\mu^{-4})\nonumber\\
 &\quad+O(q^{55/2}).
\end{align}
Setting $\mu=1$ gives a difference of $-5$ at order $q^{27}$. The table below lists the coefficients of the index $I_{A_1}(q,1,\bm 1)=\sum_{r\geq0}c_r q^{r/2}$.
\begin{center}
\begin{tabular}{rr|rr|rr}
$r$ & $c_r$ & $r$ & $c_r$ & $r$ & $c_r$ \\ \hline
0 & 1 & 19 & -1374 & 38 & 3319524 \\
1 & 0 & 20 & 2172 & 39 & -4894012 \\
2 & 0 & 21 & -3308 & 40 & 7214919 \\
3 & 0 & 22 & 4980 & 41 & -10633584 \\
4 & 0 & 23 & -7464 & 42 & 15664415 \\
5 & 0 & 24 & 11157 & 43 & -23052468 \\
6 & 3 & 25 & -16644 & 44 & 33869967 \\
7 & -6 & 26 & 25083 & 45 & -49659716 \\
8 & 12 & 27 & -38136 & 46 & 72645273 \\
9 & -18 & 28 & 58197 & 47 & -106022862 \\
10 & 27 & 29 & -88824 & 48 & 154381729 \\
11 & -36 & 30 & 135463 & 49 & -224325588 \\
12 & 53 & 31 & -205776 & 50 & 325375320 \\
13 & -72 & 32 & 310704 & 51 & -471239270 \\
14 & 108 & 33 & -465914 & 52 & 681631095 \\
15 & -178 & 34 & 694713 & 53 & -984891822 \\
16 & 309 & 35 & -1031262 & 54 & 1421719392 \\
17 & -510 & 36 & 1525546 &  &  \\
18 & 845 & 37 & -2251356 &  &  \\
\end{tabular}
\end{center}

\section{The doublet $W$ on the tensor branch and its descendants}
\label{app:rank-certificate}

At $r=45$, we compare the multiplicities of $(\mathbf 1,\mathbf 2)$ in $F/J$ and its tensor-branch image at each length $L$. We find that the kernel at $L=5$ consists of a single fermionic doublet $W$. We describe below how we establish this result and count the descendants of $W$.

\subsection{Tensor-branch count and comparison with the full index}

We compare $I_{\rm TB}$ with the full $A_1$ index in each $SU(3)_{\rm rot}\times SU(2)_F$ representation. They agree below $q^{45/2}$. The first discrepancy appears at $q^{45/2}$ in the $(\mathbf 1,\mathbf 2)$ representation, which we now examine in detail.

To count independent tensor-branch images at fixed $r$ and source length $L$, we make a coefficient matrix. Each column corresponds to a product of stress-tensor letters and their derivatives, and each row to an independent free-tensor monomial. The entry gives the coefficient of that monomial after substituting the free-tensor expressions into the composite. For example, substituting $A=x^2$ and $B=xy$ gives
\begin{equation}
 \Phi(A\partial_i B)=x^2(\partial_i x)y+x^3\partial_i y .
\end{equation}
The column for $A\partial_i B$ thus has a $1$ in the rows for $x^2(\partial_i x)y$ and $x^3\partial_i y$, and a $0$ elsewhere. Two composites with the same image give identical columns. More generally, the number of independent images is the rank of the matrix. In each representation we first compute this rank modulo total derivatives and then restore the independent derivative descendants.

At $L=5$, the image contains $26$ $({\bf 1},{\bf 2})$ representations at $r=45$ modulo total derivatives. Next, the derivative descendants can be counted at lower orders. Each derivative raises $r$ by two and transforms in the $\mathbf 3$ of $SU(3)_{\rm rot}$, so $k$ symmetric derivatives can form a singlet with the conjugate representation ${\rm Sym}^k \bar{\bf 3}$ at $r=45-2k$. At $r=43$ there are $14$ flavor doublets in the $\overline{\mathbf 3}$ modulo total derivatives, each giving one singlet after acting one derivative. At $r=41$ there are three in the $\overline{\mathbf 6}$, each giving one singlet after acting two derivatives. These exhaust the descendants at this length. The $L=5$ sector therefore contributes $26+14+3=43$ doublets including primaries and all descendants.

Only lengths $L=3,4,5$ contribute to this representation at $r=45$, with the following multiplicities.
\begin{center}
\begin{tabular}{c|rr|r}
$L$ & Non-descendants & Descendants & Total\\ \hline
3 & 0 & 35 & 35\\
4 & 71 & 504 & 575\\
5 & 26 & 17 & 43\\ \hline
All & 97 & 556 & 653
\end{tabular}
\end{center}
Since fermion parity is $(-1)^r$, all $653$ doublets enter $I_{\rm TB}$ with a minus sign. The expansion of the closed index expression in Eq.~\eqref{eq:app-closed-index} gives a multiplicity of $-654$ in the full index. Thus the contributions of this representation are
\begin{align*}
 I_{A_1} &\supset -654\,\chi_1(\mu)\,q^{45/2},\\
 I_{\rm TB} &\supset -653\,\chi_1(\mu)\,q^{45/2}.
\end{align*}
Every other representation agrees at this order. Therefore, the first difference has the character of a single fermionic flavor doublet,
\begin{equation*}
 I_{A_1}-I_{\rm TB}=-q^{45/2}\chi_1(\mu)+O(q^{23}).
\end{equation*}

\subsection{Counting composites in the quotient}

At each length $L$, we first isolate the $(\mathbf 1,\mathbf 2)$ representation in $F$ and impose the relations in $J$. Comparing the multiplicities of the quotient $F/J$ with the tensor-branch (TB) count gives
\[
\begin{array}{c|rrr}
 L & 3 & 4 & 5\\ \hline
 F & 35 & 1,040 & 1,998 \\
 F/J & 35 & 575 & 44\\
 {\rm TB} & 35 & 575 & 43
\end{array}
\]
Below we give the calculation at $L=5$ and its exact verification. At $L=3,4$ the restriction is injective. The entire difference comes from $L=5$, and the sum over $L$ in $F/J$ is $-654$, in precise agreement with the full index. We therefore construct $W$ at $L=5$.

\subsection{The graviton composite \texorpdfstring{$W$}{W}}

Of the $44$ doublets in $F/J$ at $r=45$ and $L=5$, one independent combination vanishes under tensor-branch restriction. We denote this doublet by $W$. We work with one highest-weight component per doublet, using the basis $v_a$ defined below. Let $[w]$ be a class in $F/J$ at $r=45$ and $L=5$ in $(\mathbf 1,\mathbf 2)$. In this basis, $[w]=\sum_a\ell_a([w])v_a$, where $\ell_a([w])$ is the coefficient of the $a$-th basis element $v_a$. Let $t_\alpha$ be a basis for the image of the tensor-branch restriction map $\overline{\Phi}$ in this sector. We expand $\overline{\Phi}(v_a)$ in this basis. The resulting coefficients form column $a$ of a matrix $T$ as
\begin{align}
\overline{\Phi}(v_a)&=\sum_\alpha T_{\alpha a}t_\alpha,\nonumber \\
\overline{\Phi}([w])&=\sum_{\alpha,a}
 T_{\alpha a}\ell_a([w])t_\alpha .
\label{eq:substitution-coordinates}
\end{align}

Let $k=(k_1,\ldots,k_{44})$ be the coefficients of a nonzero combination of the $v_a$ whose tensor-branch image vanishes. Solving $Tk=0$ over $\Q$ determines the ratios among the coefficients $k_a$. We normalize the $k_a$ to integers with greatest common divisor one. Then, the corresponding class is
\begin{equation}
[w_k]=\sum_{a=1}^{44}k_av_a .
\label{eq:kernel-combination}
\end{equation}
The multiplicities of the doublets at \(r=45\) and \(L=5\) are
\begin{equation}
m_{F/J}=44,\qquad m_{\im\overline{\Phi}}=43,\qquad
m_{\ker\overline{\Phi}}=1 .
\label{eq:result}
\end{equation}

We can write the kernel doublet as a product of five fermionic letters with derivatives. Set $F_i^{\dot a}=(X_i,Y_i)$ and $D^{\dot a}=\partial_i F_i^{\dot a}$ to form the flavor-singlet bilinear
\[
 K_{ij}=\epsilon_{\dot b\dot c}\,\partial_k
       (F_k^{\dot b}\partial_i F_j^{\dot c}).
\]
The kernel representative is
\begin{align}
 W^{\dot a}
 &=\tfrac13 D^{\dot a}
   \bigl[\operatorname{tr}(K^2)-(\operatorname{tr}K)^2\bigr]\nonumber\\
 &=-\tfrac23 D^{\dot a}\sum_{i<j}
   (K_{ii}K_{jj}-K_{ij}K_{ji}).
 \label{eq:w-compact}
\end{align}
The traces contract $SU(3)_{\rm rot}$ indices. In the basis $v_a$ of $F/J$, the coefficients of $[W^{\dot1}]$ agree with all $44$ entries of $k$, with $k_{25}=96$ in our normalization. Thus Eq.~\eqref{eq:w-compact} represents the nonzero class $[w_k]$. 

We can see directly why $W$ vanishes under tensor-branch restriction. In the restriction, $\Phi(F_i^{\dot a})=x^{\dot a}\psi_i$ with $x^{\dot a}=(x,y)$. Set $u_i=x\partial_i y-y\partial_i x$ and $P_j=\psi_k\partial_k\psi_j$. The flavor contraction gives $\Phi(K_{ij})=\partial_k(u_i\psi_k\psi_j)$, which, using $\partial_k\psi_k=0$, becomes
\[
 \Phi(K_{ij})=u_iP_j+(\partial_k u_i)\psi_k\psi_j .
\]
The terms in Eq. \eqref{eq:w-compact} built only from \(u_iP_j\) cancel in each combination \(K_{ii}K_{jj}-K_{ij}K_{ji}\). Every remaining term contains at least three  fermions without derivatives. The factor $\Phi(D^{\dot a})=(\partial_i x^{\dot a})\psi_i$ supplies a fourth fermion. A product of these four fermions vanishes because there are only three $\psi_i$'s. Hence $\Phi(W^{\dot a})=0$. The doublet $W^{\dot a}$ survives in $F/J$ and accounts for the leading term $-q^{45/2}\chi_1(\mu)$ in $I_{F/J}-I_{\rm TB}$ where $I_{F/J}=I_{A_1}$ still holds at this order. Its status in the interacting cohomology is discussed in the main text.

\subsection{Descendants of $W$}

Tensor-branch restriction commutes with the residual supercharges and translations, so the descendants of $W$ also lie in the kernel of the restriction $\overline\Phi$. The six residual supercharges raise the power of $q$ by $1/2$ and transform as $(\overline{\mathbf 3},\mathbf 2)$ under $SU(3)_{\rm rot}\times SU(2)_F$. The three derivatives raise it by one and transform as $(\mathbf 3,\mathbf 1)$. With $C_{ab}(\bm y)$ the rotation character of Dynkin labels $(a,b)$ and $\chi_j(\mu)$ the flavor character of Dynkin label $j$, the descendant character generated from the fermionic doublet is
\begin{equation}
 -q^{45/2}\chi_1\,
 \mathrm{PE}\!\left[-q^{1/2}\chi_1 C_{01}+q C_{10}\right]\,,
 \label{eq:w-descendant-character}
\end{equation}
where ${\rm PE}$ denotes the plethystic exponential.

We now ask whether $W$ and its descendants account for the entire kernel of the tensor-branch restriction. We first verify that these descendants are independent in $F/J$ by acting with lowering operators that preserve $J$ and reduce their degree to $r=45$, where we have explicitly constructed the quotient basis. For instance, the first supersymmetry descendants at $q^{23}$ transform in $(\overline{\mathbf 3},\mathbf 1)$ and $(\overline{\mathbf 3},\mathbf 3)$, giving $12$ independent components.

We then compare the multiplicities in $F/J$ with those on the tensor branch at each length $L$ and in each representation of $SU(3)_{\rm rot}\times SU(2)_F$. Through $q^{27}$, we find that the two counts agree at all lengths except $L=5$, where their difference is precisely accounted for by $W$ and its descendants. Thus,
\begin{equation}
 I_{F/J}-I_{\rm TB}=I_W+O(q^{55/2}).
 \label{eq:w-refined-excess}
\end{equation}
Combining this with Eq.~\eqref{eq:quotient-full-index},
we obtain
\begin{equation}
 I_{A_1}-I_{\rm TB}=I_W-q^{27}\chi_4(\mu)+O(q^{55/2}).
\end{equation}
The descendants of $W$ therefore cannot account for the fermionic fortuitous quintet whose existence we established at order $q^{27}$ in Section~\ref{sec:fortuitous-state}.

\section{Trace relations in the \texorpdfstring{$A_2$}{A2} theory}
\label{app:a2-traces}

The degree-four relation $AC-B^2=0$ in the $A_1$ theory explains the subtraction $-I_{\mathcal D[0,4]}$ in its plethystic logarithm. In the $A_2$ theory, $AC-B^2$ is generally nonzero, as the rank-two example in the main text shows. Accordingly, the $A_2$ index has no such subtraction. We now identify the relations of degrees five and six and compute their flavor representations to match them to the subtractions that appear in the $A_2$ index.

To describe the protected scalar ring of the $A_2$ theory, we use two commuting traceless $3\times 3$ matrices $Z,W$, or equivalently their joint eigenvalues modulo the Weyl group \cite[Eq.~(2.14)]{Beem:2015aoa}. The quadratic traces $A,B,C$ are $\operatorname{Tr}Z^2$, $\operatorname{Tr}ZW$, $\operatorname{Tr}W^2$. For the cubic traces we write
\begin{equation}
(d,e,f,g)=(\operatorname{Tr}Z^3,\operatorname{Tr}Z^2W,
\operatorname{Tr}ZW^2,\operatorname{Tr}W^3).
\end{equation}
The degree-five relations, between products of one quadratic and one cubic trace, are
\begin{align}
Af-2Be+Cd&=0,&
Ag-2Bf+Ce&=0.
\label{eq:a2-degree-five}
\end{align}
At degree six the relations mix products of three quadratic traces with products of two cubic traces. Writing $K=AC-B^2$, we find
\begin{align}
AK+6(df-e^2)&=0,\nonumber\\
BK+3(dg-ef)&=0,\nonumber\\
CK+6(eg-f^2)&=0.
\label{eq:a2-degree-six}
\end{align}
These identities follow by substituting $Z=\operatorname{diag}(z_1,z_2,-z_1-z_2)$ and $W=\operatorname{diag}(w_1,w_2,-w_1-w_2)$. To match the relations to the index, we first identify their flavor representations. The flavor group rotates $(Z,W)$ as a doublet. Replacing $Z$ by $Z+\epsilon W$ and taking the term linear in $\epsilon$ lowers the flavor weight by one step. At degree five, this takes $Af-2Be+Cd$ to $Ag-2Bf+Ce$, so the two relations form a flavor doublet. At degree six, it takes the first relation to twice the second and the second to the third, giving a flavor triplet. Each scalar factor carries $q^{3/2}$ in this sector, so the two relations start at $q^{15/2}\chi_1$ and $q^9\chi_2$. These are the leading terms of $I_{\mathcal D[1,4]}$ and $I_{\mathcal D[2,4]}$, respectively. The full refined index check through $q^9$ gives
\begin{multline}
\operatorname{PE}[I_{\mathcal D[2,0]}+I_{\mathcal D[3,0]}]-I_{A_2}\\
=I_{\mathcal D[1,4]}+I_{\mathcal D[2,4]}+O(q^{19/2}).
\end{multline}

\section{The quotient character in the Schur specialization}
\label{app:schur-quotient}

In the Schur limit $M=uv$, the nilpotent supercharge $\mathcal Q=Q_3^{\dot 2}$ carries fugacity $uv/M=1$. States paired by $\mathcal Q$ therefore cancel in the index at fixed powers of $u$, $v$ and $Q=qy_3$. We will show that the remaining states in $F/J$ reproduce the full Schur index of the $A_1$ theory to all orders.

Let $H$ be the operator that counts the sum of the exponents of $u$ and $v$ in the Schur limit. Its eigenvalues on the twelve letters are
\[
\begin{array}{c|ccc}
(A,B,C)&4&2&0\\
(X_1,X_2,X_3)&3&3&4\\
(Y_1,Y_2,Y_3)&1&1&2\\
(Z_1,Z_2,Z_3)&3&3&2
\end{array}
\]
while $\partial_1$ and $\partial_2$ each increase $H$ by one and $\partial_3$ leaves it unchanged. Thus the only generators with $H=0$ are $C$ and its $\partial_3$ derivatives.

To show that all states with $H>0$ pair under $\mathcal Q$, we construct a fermionic operator $S$ satisfying $\{\mathcal Q,S\}=H$ on $F/J$. We first define $S$ on $F$. Its only nonzero actions on the undifferentiated letters are
\begin{align*}
 S X_3&=2A,& S Y_3&=2B,\\
 S Z_1&=-\tfrac52 X_2,& S Z_2&=\tfrac52 X_1 .
\end{align*}
On products we use the graded Leibniz rule, and on derivatives we impose
\[
 [S,\partial_1]=Q_2^{\dot1},\qquad
 [S,\partial_2]=-Q_1^{\dot1},\qquad [S,\partial_3]=0 .
\]
With this choice, $S$ preserves the Schur weights. The supersymmetry transformations give $\{\mathcal Q,S\}=H$ on each letter. For example, $\{\mathcal Q,S\}A=2SX_3=4A$. Since $\{\mathcal Q,Q_2^{\dot1}\}=\partial_1$ and $\{\mathcal Q,Q_1^{\dot1}\}=-\partial_2$, the anticommutator counts each $\partial_1$ and $\partial_2$ once and commutes with $\partial_3$. The identity thus extends to all derivatives and products.

It remains to check that $S$ preserves the relations in $J$. Let $\mathcal R$ denote any of the $64$ ordered supersymmetry descendants of $R$ in Eq.~\eqref{eq:relation-ideal}, including $R$ itself. By exact linear algebra over $\Q$, we verified that each $S\mathcal R$ is a linear combination of these relations and their derivatives. This finite check suffices because
\[
 S(\partial_i \mathcal R)=\partial_i(S\mathcal R)+[S,\partial_i]\mathcal R.
\]
Both terms belong to $J$, since $J$ is closed under translations and supersymmetry. Iterating this argument and applying the graded Leibniz rule gives $S(J)\subseteq J$.

Now let $w$ be a $\mathcal Q$-closed operator in $F/J$ with $Hw=d\,w$ and $d>0$. Then
\begin{equation}
 w=\frac{1}{d}\{\mathcal Q,S\}w
 =\mathcal Q\left(\frac{Sw}{d}\right).
\end{equation}
Thus only the $H=0$ sector contributes. It contains only bosonic operators, so none can pair under $\mathcal Q$. All $64$ relations have $H\geq2$, and neither differentiation nor multiplication can lower $H$. The operators $\partial_3^k C$ therefore freely generate this sector. Since $C$ has weight $q^3\mu^{-2}=Q^2$ at $M=uv$, each $\partial_3^k C$ contributes a generator of weight $Q^{k+2}$. We obtain
\begin{equation}
 \left.I_{F/J}\right|_{M=uv}
 =\prod_{n=2}^{\infty}(1-Q^n)^{-1}
 =\left.I_{A_1}\right|_{M=uv}.  
\end{equation}
The last equality follows from the $\mathcal W_2$ vacuum character in Appendix~\ref{app:closed-index}. In particular, the contribution of the fermionic fortuitous quintet at $q^{27}$ identified in Section~\ref{sec:fortuitous-state} cancels against other contributions in the Schur limit. The refined index allows us to resolve this quintet.

\section{Four-dimensional graviton counting and the fortuitous threshold}
\label{app:4d-gravitons}

\subsection{Graviton composites at finite rank}
In four-dimensional $\mathcal N=4$ Yang-Mills theory, the single-graviton multiplets $S_n$ are generated by the symmetrized scalar traces
\begin{equation}
 \operatorname{Tr}\!\left(\phi^{(i_1}\cdots\phi^{i_n)}\right).
\end{equation}
The three BPS adjoint scalars obey $Q\phi^i=0$. The differential on an adjoint fermion contains a scalar commutator, $Q\psi_k\propto\epsilon_{kij}[\phi^i,\phi^j]$. Scalar orderings inside a trace thus differ by $Q$-exact terms. The supercharges preserving the BPS bound produce the remaining letters in $S_n$, and $D_{+\dot +}$ and $D_{+\dot -}$ generate their derivative descendants. At finite gauge rank, Cayley-Hamilton identities express the symmetric scalar traces above degree $N$ in terms of lower-degree ones. The same reduction applies to their descendants by the Leibniz rule. For $SU(2)$ the only generating multiplet is $S_2$, the BPS part of the stress-tensor multiplet. Products of its cohomology classes give the multigraviton sector \cite[Sec.~2.1]{Choi:2023znd}.

\subsection{Computing the graviton index by Cartan restriction}
For each elementary adjoint letter $V$, substitute $V=\operatorname{diag}(\ell,-\ell)$ in the graviton representatives. The Weyl reflection sends all $\ell$ to $-\ell$, and the two covariant derivatives act as ordinary derivatives on the diagonal fields. Examples of the substituted generators, up to normalization, are
\begin{equation}
 xy,\qquad x\lambda_\pm,\qquad
 xf-\tfrac12\psi_2\psi_3,\qquad
 \psi_1\lambda_\pm+2y\partial_\pm z .
\end{equation}
Here $x,y,z$ are scalar eigenvalues, $\lambda_\pm$ and $\psi_i$ are fermionic eigenvalues, and $f$ is the eigenvalue of the BPS field strength. Each supersymmetric combination is a single generator. Keeping both derivatives and the gaugino letters gives the full-sector calculation of Ref.~\cite[Eqs.~(2.18)--(2.20)]{Choi:2023znd}. One expands products of the generators in independent free-field monomials, with the free equations of motion imposed, and computes their weighted index. Its supertrace is the graviton index $I_{\rm grav}$. In the construction of $I_{\rm TB}$ in the main text, the free tensor takes the place of the diagonal matrix of a vector multiplet.

A $Q$-exact graviton polynomial vanishes under Cartan restriction. To count distinct graviton classes from their Cartan images, we also need the following condition. If two graviton composites give the same polynomial on the Cartan, their difference must be $Q$-exact, so they represent the same cohomology class. For example, set $U_{XY}=\operatorname{Tr}(XY)$ for traceless $2\times2$ scalar matrices. Then
\begin{align}
 U_{XX}U_{YY}-U_{XY}^2
 &=-\tfrac12\operatorname{Tr}([X,Y]^2) \nonumber\\
 &=Q\!\left[-\tfrac12\operatorname{Tr}(\psi[X,Y])\right],
\end{align}
where $Q\psi=[X,Y]$ in the chosen normalization. This gives an explicit boundary for a scalar relation visible on the Cartan. In Ref.~\cite{Kim:2026mch}, this converse is proven for the $SU(2)$ BMN sector. For $SU(3)$ and $SU(4)$, however, the same reference explicitly constructs \emph{non-Coulomb} graviton operators, which vanish on the Cartan but are not $Q$-exact. At higher rank, Cartan restriction therefore undercounts the graviton classes.

The number of classes can instead be obtained by comparing cohomology classes directly with non-Abelian matrices. If $\mathcal V$ is the collection of multigraviton representatives and $\mathcal B=\im Q$ is the space of boundaries in the same grading, the number of independent multigraviton classes is
\begin{equation}
 \dim(\mathcal V+\mathcal B)-\dim\mathcal B .
\end{equation}
This count includes derivatives and imposes the gauge trace identities at finite rank. Subtracting the number of independent multigraviton classes from the dimension of the full cohomology gives the number of classes outside the multigraviton sector, therefore the fortuitous sector \cite[Secs.~4.1 and 4.3]{Chang:2022mjp}.

\subsection{Subtraction and the first fortuitous class}
With $t$ the total-charge fugacity of Ref.~\cite{Choi:2023znd}, the full refined $SU(2)$ index and the graviton index agree below $t^{24}$. Their difference starts as $-t^{24}$. Through $t^{31}$ the difference agrees with $-t^{24}\chi_D$, where $\chi_D=1+O(t)$ is the descendant factor in Eq.~(3.49) of Ref.~\cite{Choi:2023znd}. This full-index factor includes the action of the residual supercharges as well as the two holomorphic derivatives. An independent non-Abelian cohomology calculation finds one extra fermionic class at the threshold, with $E=19/2$, $R_i=3/2$ and $J_1=J_2=5/2$. An explicit representative $O_{24}$ is $Q$-closed by finite-rank relations and survives modulo $Q$-boundaries. The class $O_{24}$ contributes the leading term $-t^{24}$. Including its BPS descendants reproduces the difference $I_{\rm full}-I_{\rm grav}$ through order $t^{31}$ \cite{Chang:2022mjp,Choi:2022caq,Choi:2023znd,Chang:2024zqi}.

\subsection{Comparison with $F/J$ count}
We now comment on the $F/J$ count used in the main text. Here $F$ is the free graded-commutative algebra on the single-graviton generators, and $J$ is the ideal generated by the scalar trace relations and their superconformal descendants. If $J$ contained all relations among graviton composites, $F/J$ would count the multigraviton classes correctly. An element of $F/J$ whose Cartan image vanishes therefore admits two interpretations:
(i) a non-Coulomb graviton, which is a nontrivial class, or
(ii) a $Q$-exact combination, which is a relation in cohomology not generated by $J$. The non-Abelian comparison above distinguishes the two.

For $SU(2)$, the graded character of $F/J$ agrees with the graviton index, and hence with the full index, through $t^{23}$. At $t^{24}$ two distinct deviations appear, as shown in Table~\ref{tab:su2-singlet-t24}, which compares the numbers of classes from $F/J$, from the non-Abelian graviton count and from the full cohomology. The extra fermionic class in the full cohomology at $(E,R,J)=(\tfrac{19}{2},\tfrac32,\tfrac52)$ is the fortuitous class $O_{24}$. Separately, $F/J$ contains one bosonic element at $(10,2,2)$ beyond the graviton count. This element vanishes on the Cartan, and it turn out to be $Q$-exact by non-abelian computation. It is therefore of type (ii): corresponding to an additional relation that is not generated by $J$.
We can further improve the counting by including this additional relation among the generators of $J$. Remarkably, the graded character of the resulting quotient reproduces the graviton index up to $O(t^{40})$.
\begin{table}[htbp]
\centering
\begin{tabular}{c|ccc}
\hline\hline
$(E,R,J)$ & $F/J$ & Graviton & Full cohomology \\
\hline
$(9,1,3)$                                 & 3  & 3  & 3 \\
$(\frac{19}{2},\frac{3}{2},\frac{5}{2})$  & 11 & 11 & 12 \\
$(10,2,2)$                                & 13 & 12 & 12 \\
\hline\hline
\end{tabular}
\caption{Numbers of $SU(3)_R\times SU(2)$ singlet cohomology classes at
order $t^{24}$ in $\mathcal N=4$ $SU(2)$ SYM, with $R_1=R_2=R_3=R$ and
$J_1=J_2=J$. }
\label{tab:su2-singlet-t24}
\end{table}

\end{document}